\documentclass[journal,twoside]{IEEEtran}

\usepackage{amsmath,amssymb,amsthm}
\usepackage{graphicx}
\usepackage{booktabs}
\usepackage{tikz}
\usetikzlibrary{arrows.meta,positioning}
\usepackage[colorlinks=false,pdfborder={0 0 0}]{hyperref}

\newtheorem{proposition}{Proposition}
\newtheorem{theorem}{Theorem}
\newtheorem{lemma}{Lemma}

\newtheorem{conjecture}{Conjecture}
\newtheorem{remark}{Remark}

\newcommand{\eps}{\epsilon}
\newcommand{\epsb}{\bar{\eps}}
\newcommand{\Rset}{\mathbb{R}}

\begin{document}

\title{Small-Erasure Expansions of Dual Bounds for the
$(1,\infty)$-Constrained BEC}

\author{Ajay~Mohanan%
\thanks{The author was with the Department of Electrical Engineering,
Indian Institute of Technology Madras, Chennai 600036, India. He is now
with Lattice Space Private Limited, India (e-mail:
ajay@latticespace.in).}%
}

\maketitle

\begin{abstract}
We study small-erasure expansions of cycle-balanced dual bounds for the
binary erasure channel under the $(1,\infty)$ runlength constraint.
Explicit output-history test distributions give locally analytic branches
at every finite memory. We prove that every memory at least two matches
the known capacity value and first derivative, and that every memory at
least three shares one quadratic coefficient, in closed form. With an
explicit first-order Markov input this bounds the limiting second-order
behaviour of capacity by exact expressions, with no second-order
capacity expansion assumed. Ten coefficients are computed, with
numerical evidence for a stabilisation conjecture.
\end{abstract}


\section{Introduction}
\IEEEPARstart{T}{he} capacity of the $(1,\infty)$-runlength constrained
binary erasure channel (BEC) is not known in closed form. All
logarithms are base two; $\ln$ denotes the natural logarithm and
$h_b(\cdot)$ the binary entropy in bits. Upper bounds
come from the feedback capacity, computed exactly by Sabag, Permuter and
Kashyap \cite{sabag2016}, and from dual (Topsoe--Kemperman)
bounds \cite{topsoe1967,kemperman1974}, which evaluate an output metric
under an auxiliary \emph{test distribution} and are valid for every
admissible choice of it. Thangaraj \cite{thangaraj2017} showed that
Markov test distributions matched to the constraint graph improve on the
feedback bound (see also \cite{isit2018}), and Huleihel \emph{et al.}
\cite{huleihel2021} later cast the technique as a dynamic program for
the unifilar and input-driven subclasses of finite-state channels. On the achievability side, Li and Han \cite{lihan2018} derived
asymptotic expansions of the Markov-input information rates, and
Rameshwar and Kashyap \cite{rameshwar2021} gave numerically computable
lower bounds.

Dual bounds for this channel are normally reported as numerical curves,
which makes it hard to say what a bound certifies about capacity, or
what increasing the test distribution's memory buys. We instead expand
the bound in powers of $\eps$ about $\eps = 0$ and track the
coefficients with memory. We give explicit test distributions on
\emph{output histories}, with a
cycle-balanced construction and an edge-potential certificate that makes
it checkable (Sections~\ref{sec:model}--\ref{sec:cycles}); we establish
local analyticity at every finite memory, with exact constant
coefficients at all memories and exact linear coefficients for every
$\mu\ge2$ (Lemma~\ref{lem:nonsing}, Theorem~\ref{thm:main}); we evaluate
the quadratic coefficient in closed form and show it is the same at every
memory at least three (Theorem~\ref{thm:quad}); we bound the $\liminf$ and
$\limsup$ of the capacity's normalised second-order residual by exact
expressions, using an explicit first-order Markov input and assuming no
second-order capacity expansion (Section~\ref{sec:capacity}); and we
report ten computed coefficients with the stabilisation conjecture
suggested by them (Section~\ref{sec:higher}, Table~\ref{tab:coeff}).

\emph{Prior work and new results.} The memory-one and memory-two bounds
are those of \cite{thangaraj2017}; potential/cycle cancellation and
posterior averaging with finite-order Markov extension are standard, not
claims of this letter. Li and Han \cite{lihan2018} establish the
capacity's first-order behaviour and the first-order Markov rate
expansions, so neither the capacity slope nor that expansion is new.
New here: local analyticity at every finite memory, exact first-order
agreement of every $\mu\ge2$ branch, and the closed-form quadratic
coefficient shared by every memory at least three, which with an
explicit admissible input gives exact bracket endpoints. The higher
computed coefficients and the stabilisation conjecture are reported as
such.

Throughout, $B_\mu$ denotes a dual upper bound built from a test
distribution of output memory $\mu$, with coefficients $b_j^{(\mu)}$,
and $C$ the capacity, with coefficients $C_j$. Output test-distribution
memory and input Markov order are kept separate.

\section{Channel Model and Dual Bound}
\label{sec:model}

\subsection{Constrained BEC and input graph}
The BEC with erasure probability $\eps$ has input alphabet
$\mathcal{X} = \{0,1\}$, output alphabet $\mathcal{Y} = \{0,1,E\}$ and
transition matrix
\begin{equation}
P_{Y|X} =
\begin{bmatrix}
1-\eps & 0 & \eps\\
0 & 1-\eps & \eps
\end{bmatrix}.
\label{eq:bec}
\end{equation}
Inputs obey the $(1,\infty)$-runlength constraint: no two consecutive
$1$s. Let $\mathcal{S}_n \subset \mathcal{X}^n$ denote the admissible
input blocks. The noiseless capacity of the constraint is $\log_2\phi$
with $\phi = (1+\sqrt5)/2$; the unconstrained BEC capacity is
$1-\eps$. We write $C(\eps)$ for the constrained capacity.

\begin{figure}[t]
\centering
\begin{tikzpicture}[->,>={Stealth[round]},shorten >=1pt,semithick,
  every node/.style={font=\scriptsize},
  st/.style={draw,circle,minimum size=6.5mm,inner sep=0pt,font=\small}]
\node[st] (A) at (0,0)   {$0$};
\node[st] (B) at (1.7,0) {$1$};
\path (A) edge [loop above,looseness=6] node[above] {$T(0,0)$} (A)
      (A) edge [bend left=25] node[above] {$T(0,1)$} (B)
      (B) edge [bend left=25] node[below] {$T(1,0)$} (A);
\node at (0.85,-1.75) {(a) $\mu = 1$};
\node[st] (C) at (3.5,0)     {$00$};
\node[st] (D) at (5.6,0)     {$01$};
\node[st] (E) at (5.6,-1.35) {$10$};
\path (C) edge [loop above,looseness=6] node[above] {$T(0,0,0)$} (C)
      (C) edge node[above] {$T(0,0,1)$} (D)
      (D) edge [bend right=22] (E)
      (E) edge [bend right=22] (D)
      (E) edge node[below left,xshift=6pt,yshift=2pt] {$T(1,0,0)$} (C);
\node[anchor=west] at (5.95,-0.40) {$T(0,1,0)$};
\node[anchor=west] at (5.95,-0.98) {$T(1,0,1)$};
\node at (4.9,-1.95) {(b) $\mu = 2$};
\end{tikzpicture}
\caption{Input graph $G_\mu$ of the $(1,\infty)$-constrained BEC. Edge
labels index path metrics. For $\mu = 2$ the state $11$ is infeasible
and the five admissible triples give five arcs.}
\label{fig:states}
\end{figure}
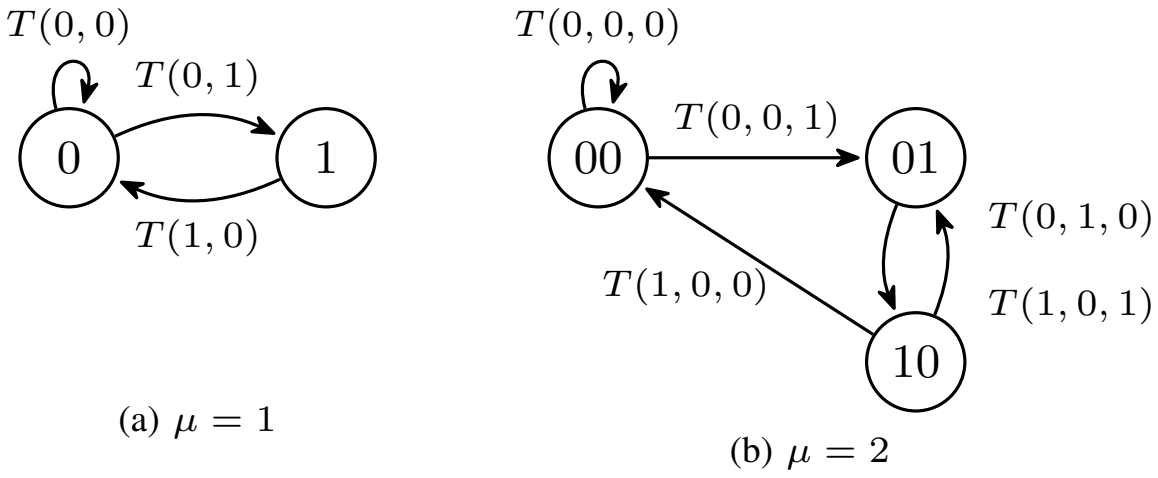

Taking the last $\mu$ input symbols as state gives the input graph
$G_\mu$ of Fig.~\ref{fig:states}. Its vertex and edge counts are
Fibonacci:
\begin{equation}
N_\mu = F_{\mu+2}, \quad E_\mu = F_{\mu+3}, \quad
E_\mu - N_\mu + 1 = F_{\mu+1}+1,
\label{eq:fib}
\end{equation}
with $F_0 = 0$, $F_1 = 1$, so the graph and its cycle rank grow like
$\phi^\mu$. For $\mu = 2$ there are three vertices and \emph{five}
edges: the triple $101$ is admissible, so the arc
$10 \to 01$ labelled $T(1,0,1)$ is present, and the alternating cycle
$01 \to 10 \to 01$ exists. Cycle rank three for $\mu = 2$ gives the two independent
balance conditions in \eqref{eq:c2eq} below.

\subsection{Test distributions on output histories}
Let $Q_n$ be a distribution on $\mathcal{Y}^n$ that is Markov of order
$\mu$ in the \emph{output} process, with a fixed initial distribution
and full support on every output sequence reachable under
\eqref{eq:bec}. The dual bound \cite{topsoe1967,kemperman1974} reads
\begin{equation}
C(\eps) \;\le\; \limsup_{n\to\infty} \frac{1}{n}
\max_{x^n \in \mathcal{S}_n} D\!\left(P(\cdot\mid x^n)\,\|\,Q_n\right).
\label{eq:dual}
\end{equation}
Conditioning is on output histories, not input states: at $\mu = 2$
there are eight feasible output histories against three input states,
since an erasure may occupy either position, so the rows of $Q$
following an erasure cannot be omitted.

For $\mu = 1$, writing $\epsb = 1-\eps$ and ordering symbols
$0, E, 1$, the family we use is
\begin{equation}
Q =
\begin{bmatrix}
\beta\epsb & \eps & (1-\beta)\epsb\\[1pt]
\dfrac{\epsb}{2-\beta} & \eps & \dfrac{(1-\beta)\epsb}{2-\beta}\\[4pt]
\epsb & \eps & 0
\end{bmatrix},
\label{eq:testdist}
\end{equation}
rows indexed by the previous output $0$, $E$, $1$; each sums to one, and
the third encodes that a $1$ is never followed by a $1$. The erasure row
carries no free parameter of its own: it is the renormalised
$\beta$-mixture of the other two, with normaliser $2-\beta$, which is
the quantity appearing in \eqref{eq:b1}. One free parameter $\beta$
therefore remains. Section~\ref{sec:construction} obtains this row, and
its analogues at every memory, from a single rule.

\section{Cycle-Balanced Construction}
\label{sec:cycles}

Fix $Q$. For a periodic admissible input, \eqref{eq:dual} reduces to a
per-symbol metric on each arc of $G_\mu$. The arc indexed by
$x^{\mu+1} = (x_1,\dots,x_{\mu+1})$, leaving the state
$x^\mu = (x_1,\dots,x_\mu)$, carries
\begin{equation}
w_{x^{\mu+1}} = \sum_{y^\mu} P(y^\mu \mid x^\mu)\,
D\big(P(\cdot\mid x_{\mu+1})\,\big\|\,Q(\cdot\mid y^\mu)\big),
\label{eq:metric}
\end{equation}
the sum running over all erasure patterns in the output history and the
divergence averaging over the current output as well. Since
$Q(E\mid y^\mu) = \eps$ for every history, \eqref{eq:metric} simplifies
to $\epsb\sum_{y^\mu} P(y^\mu\mid x^\mu)\log_2[\epsb/Q(x_{\mu+1}\mid
y^\mu)]$. The limiting objective in \eqref{eq:dual} is the maximum mean
of a directed cycle of $G_\mu$ under these weights.

Equalising all cycle means is a \emph{sufficient} construction, not a
proved optimum over test distributions; we therefore call it the
cycle-balanced construction, following \cite{thangaraj2017}. It is
certified as follows.

\begin{lemma}
\label{lem:pot}
If there exist $U \in \Rset$ and $h : V(G_\mu) \to \Rset$ with
\begin{equation}
w_e - U = h(\mathrm{head}\,e) - h(\mathrm{tail}\,e)
\quad\text{for every arc } e,
\label{eq:pot}
\end{equation}
then every directed cycle of $G_\mu$ has mean $U$, and
$C(\eps) \le U$.
\end{lemma}
\begin{IEEEproof}
Summing \eqref{eq:pot} along a directed cycle telescopes the right-hand
side to zero, so the cycle has total weight $U$ times its length.
Summing instead along an admissible input path of length $n$ gives
$(n-\mu)U$ plus a difference of endpoint potentials; that difference and
the contribution of the fixed initial distribution are both $O(1)$, so
they vanish on dividing by $n$ in \eqref{eq:dual}.
\end{IEEEproof}

Equation \eqref{eq:pot} is a real, signed identity on directed arcs, and
is the certificate we verify numerically; a cycle basis over binary
arithmetic would not by itself establish it, and self-loops and opposing
arcs need no special treatment. In practice \eqref{eq:pot} is imposed on
a spanning tree to define $h$, leaving $F_{\mu+1}+1$ independent cycle
conditions.

\subsection{The construction at every memory}
\label{sec:construction}

Both the test distribution and the elimination of erasure rows follow
from one choice. Let $\{\theta_s\}$ parameterise an order-$\mu$ Markov
source on $\mathcal{X}$ obeying the constraint: from a state
$s \in V(G_\mu)$ ending in $0$ the next symbol is $0$ with probability
$\theta_s$, and from a state ending in $1$ it is $0$ with probability
one. This gives $F_{\mu+1}$ free parameters. Write $\pi$ for the stationary distribution of the source and
$P(c\mid s)$ for its transition law. Define an order-$\mu$ Markov test
kernel whose transition rows are the source-induced finite-history
conditional output probabilities:
\begin{equation}
Q(c \mid y^\mu) = \epsb\,
\frac{\sum_{s \sim y^\mu} \pi(s)P(c\mid s)}
     {\sum_{s \sim y^\mu} \pi(s)},
\qquad Q(E \mid y^\mu) = \eps,
\label{eq:Qgeneral}
\end{equation}
where $c \in \{0,1\}$ and $s \sim y^\mu$ means $s$ agrees with $y^\mu$ in
every unerased position; the parameters range over the interior
$0 < \theta_s < 1$. Histories that cannot occur may be given arbitrary normalised
rows, since they never enter a metric. An erased position is a wildcard averaged under $\pi$; at $\mu = 1$ this
returns the middle row of \eqref{eq:testdist}, since
$\pi \propto (1,1-\beta)$ has normaliser $2-\beta$. The output process
is not itself order-$\mu$ Markov: at $\mu = 1$ an observed $1$ two steps
back forces the erased symbol between to be $0$, changing the predicted
probability of a zero from $1/(2-\beta)$ to $\beta$. Nevertheless
\eqref{eq:Qgeneral} is a valid auxiliary law, which is all
\eqref{eq:dual} requires.

It reproduces Proposition~\ref{prop:m2}: at $\mu = 2$ stationarity
relates its two parameters to $P(0\mid00)$ and $P(0\mid10)$, under which
\eqref{eq:Qgeneral} returns the memory-two rows.

Substituting \eqref{eq:Qgeneral} into \eqref{eq:metric} and imposing
\eqref{eq:pot} gives a square system: the $F_{\mu+1}$ parameters, the
$N_\mu-1$ gauged potentials and $U$ number
$F_{\mu+1}+F_{\mu+2}=F_{\mu+3}$, the arc count. At $\eps = 0$ every history is unerased,
\eqref{eq:Qgeneral} reduces to $P(c\mid s)$, and \eqref{eq:pot} states
that all cycles carry equal mean log-probability: the solution is the
Shannon--Parry measure of $G_\mu$ and $U = \log_2\phi$ for every $\mu$.
This proves the first claim of Theorem~\ref{thm:main} at all memories.

The memory-one and memory-two bounds of \cite{thangaraj2017} come out of
this construction as follows.

\begin{proposition}[$\mu = 1$, \cite{thangaraj2017}]
\label{prop:m1}
For $\eps \in [0,1)$,
\begin{align}
C(\eps) &\le B_1(\eps) = \epsb^2\log_2\tfrac{1}{\beta^*}
+ \eps\epsb\log_2(2-\beta^*), \label{eq:b1}\\
&\text{where } (\beta^*)^{2\epsb} = 1-\beta^*,\ \beta^*\in(0,1).
\label{eq:c1eq}
\end{align}
\end{proposition}

The root is unique since $\beta \mapsto \beta^{2\epsb}+\beta$ increases
strictly from $0$ to $2$ on $(0,1)$, where \eqref{eq:b1}'s logarithm
arguments are positive.

\begin{proposition}[$\mu = 2$, \cite{thangaraj2017}]
\label{prop:m2}
At $\mu = 2$ the construction has two free parameters
$(\alpha^*,\beta^*)$, fixed by equalising the normalised metrics of the
three cycles of Fig.~\ref{fig:states}(b),
\begin{equation}
w_{010}+w_{101} = 2w_{000}, \qquad
w_{001}+w_{010}+w_{100} = 3w_{000},
\label{eq:c2eq}
\end{equation}
on the analytic branch through $\alpha_0 = \tfrac12(1+1/\sqrt5)$,
$\beta_0 = \phi^{-1}$ described below; $B_2$ is the common cycle mean.
Expanding \eqref{eq:metric} with \eqref{eq:Qgeneral} specialised to
$\mu = 2$ turns \eqref{eq:c2eq} into two equations in
$(\alpha^*,\beta^*)$ whose two
sides vanish at $\eps = 0$, and solving them recovers the closed form of
\cite[Sec.~V]{thangaraj2017}.
\end{proposition}

\section{Small-Erasure Expansions}
\label{sec:expansion}

Branches are selected by their zero-erasure limits and analytic
continuation; positivity alone does not single out a root. At
$\eps = 0$ every free parameter equals $\beta_0 = \phi^{-1}$ and the
solution is the Shannon--Parry measure; call this the \emph{Parry
point}.

\begin{lemma}
\label{lem:nonsing}
For every finite $\mu$, the Jacobian of the system \eqref{eq:pot} with
the family \eqref{eq:Qgeneral}, in the unknowns $(\theta,h,U)$ with one
potential fixed, is nonsingular at the Parry point. Hence a unique
locally analytic branch $(\theta(\eps),h(\eps),U(\eps))$ exists at
$\eps = 0$, and $B_\mu$ is analytic there; in particular every
truncation of its Taylor series at order $K$ has an $O(\eps^{K+1})$
remainder.
\end{lemma}
\begin{IEEEproof}
At $\eps = 0$ the metric is $w_e = -\log_2 p_e$ with $p_e = P(c\mid s)$,
so a kernel vector satisfies $-\delta p_e/(p_e\ln2) - \delta U
= \delta h(\mathrm{head}\,e) - \delta h(\mathrm{tail}\,e)$. Multiplying
by $p_e$ and summing over the arcs leaving each state kills
$\sum\delta p_e$, the rows staying normalised, and leaves
$(I-P)\delta h = \delta U\mathbf{1}$ with $P$ the transition matrix of
$G_\mu$ at the Parry point. Multiplying on the left by the stationary row
vector gives $\delta U = 0$; irreducibility forces $\delta h$ constant,
hence zero by the gauge, and each arc equation then forces
$\delta p_e = 0$, so $\delta\theta = 0$.
The metric is analytic there: the stationary probabilities vary
analytically, every denominator in \eqref{eq:Qgeneral} and every
prediction on an admissible arc stays positive, and the erasure
divergence cancels, leaving no $\eps\log\eps$ term. The implicit
function theorem gives the branch.
\end{IEEEproof}

The result is local and does not establish continuation over all of
$[0,1)$. For $\mu = 2$, with \eqref{eq:c2eq} written as the differences
$w_{010}+w_{101}-2w_{000}$ and $w_{001}+w_{010}+w_{100}-3w_{000}$ in
natural logarithms, the Jacobian determinant in $(\alpha,\beta)$ at
$(\alpha_0,\beta_0)$ is $(125+55\sqrt5)/2$; that value depends on the
residuals' scaling, its nonvanishing does not.

\subsection{Constant and linear coefficients}
Write $B_\mu(\eps) = \sum_{j\ge0} b_j^{(\mu)}\eps^j$ near $\eps=0$.

\begin{theorem}
\label{thm:main}
For every $\mu \ge 1$, $b_0^{(\mu)} = \log_2\phi$. Let
$H_m = H(X_0 \mid X_{-m})$ under the Shannon--Parry source. Then
\begin{align}
b_1^{(1)} &= H(X_0) - 2H_1
= \frac{\tfrac12\ln 5 - (2+1/\sqrt5)\,\ln\phi}{\ln 2}, \label{eq:b1closed}\\
b_1^{(\mu)} &= H_2 - 2H_1 = \frac{1}{\sqrt5} - 1,
\qquad \mu \ge 2. \label{eq:b2closed}
\end{align}
\end{theorem}
\begin{IEEEproof}
The claim for $b_0^{(\mu)}$ is the Shannon--Parry reduction of
Section~\ref{sec:construction}. For the linear terms, let
$\nu_e = \pi_0(s)p_0(e\mid s)$ be the stationary Parry arc flow and
average \eqref{eq:pot} under $\nu$. The potential terms cancel because
$\nu$ is stationary, leaving
$U(\eps) = \sum_e \nu_e\,w_e(\theta(\eps),\eps)$, which is
differentiable at $0$ by Lemma~\ref{lem:nonsing}. The contribution of
$\theta'(0)$ vanishes by row normalisation, since
$-(1/\ln2)\sum_s \pi_0(s)\sum_{e:\,\mathrm{tail}\,e = s}\delta p_e = 0$,
so only the erasure-pattern probabilities in \eqref{eq:metric}
contribute. At first order exactly one position is erased. The explicit
factors $\epsb$ give $-(\mu+1)H_1$. For $\mu \ge 2$, erasing any of the
$\mu-1$ older history positions leaves the prediction unchanged, because
the Parry process is first-order Markov, contributing $(\mu-1)H_1$;
erasing the most recent position replaces the one-step prediction by the
two-step one, contributing $H_2$. Summing gives $H_2 - 2H_1$, which at
$\beta_0 = \phi^{-1}$ equals $-2\beta_0^2/(2-\beta_0) = 1/\sqrt5-1$. For
$\mu = 1$ there is no older position and erasing the only one leaves the
marginal, giving $H(X_0) - 2H_1 = $ \eqref{eq:b1closed}.
\end{IEEEproof}

The value \eqref{eq:b2closed} is the known linear capacity coefficient
$C_1$ \cite[Cor.~3.3]{lihan2018}: every bound with $\mu \ge 2$ is exact
to first order, and the memory-one bound is not.

\subsection{The quadratic coefficient, exactly}
\label{sec:stab}

Theorem~\ref{thm:main} settles $b_0$ at $\mu = 1$ and $b_1$ at
$\mu = 2$. The next coefficient settles at $\mu = 3$, and it too is
exact. Let $H_m$ be as in Theorem~\ref{thm:main}, put $r = \sqrt5$, and
define
\begin{equation}
A \;=\; H_3 - 2H_2 + H_1 \;=\; -2 + \tfrac{6r}{5}
+ \Big(\tfrac32 - \tfrac{9r}{10}\Big)\log_2 3 .
\label{eq:Adef}
\end{equation}

\begin{theorem}
\label{thm:quad}
For every $\mu \ge 3$,
\begin{equation}
b_2^{(\mu)} \;=\; A + \Big(\tfrac{12r}{25} - 1\Big)\ln 2 ,
\label{eq:U2}
\end{equation}
independently of $\mu$, while
$b_2^{(2)} = b_2^{(3)} + \big(H(X_0) - H_3\big) > b_2^{(3)}$. Memory
three is therefore the earliest quadratic settling memory, and its
quadratic upper coefficient is shared by every higher-memory branch.
\end{theorem}
\begin{IEEEproof}
Average \eqref{eq:pot} under the \emph{fixed} stationary Parry arc flow
$\nu_0$, which cancels the potentials and gives
$B_\mu(\eps) = F_\mu(\theta(\eps),\eps)$ with
$F_\mu(\theta,\eps) = \sum_e \nu_0(e)\,w_e(\theta,\eps)$. At the Parry parameters, grouping the erasure patterns in
\eqref{eq:metric} by the lag of the most recent unerased coordinate gives
\begin{equation}
F_\mu(\theta_0,\eps) = \epsb^{\,2}\!\!\sum_{k=0}^{\mu-1}\!\eps^k H_{k+1}
+ \epsb\,\eps^{\mu}H(X_0),
\label{eq:Fmu}
\end{equation}
whose quadratic coefficient is $H_3 - 2H_2 + H_1 = A$ as soon as
$\mu \ge 3$; for $\mu = 2$ the sum stops at $H_2$ and the last term
contributes $H(X_0)$ instead of $H_3$, which is the stated gap. Using
$P^3(0\mid 0) = 3\beta^3$ and $P^3(1\mid 0) = 2\beta^4$ with
$\beta = \phi^{-1}$, the $\ln\phi$ terms cancel and $A$ reduces to
\eqref{eq:Adef}; the three-step prediction is what introduces $\log_2 3$.
For the source response put $a_s = \theta_s'(0)$ and
$\ell_m(c\mid x) = -\log_2 P^m(c\mid x)$. Differentiating the arc metric
at fixed Parry parameters, the first-order forcing on arc $(s,c)$ is
$g_1(s,c) = -2\ell_1(c\mid \mathrm{last}(s))
+ \ell_2(c\mid \mathrm{penult}(s))$ for every $\mu \ge 2$, the older
single-erasure terms cancelling the extra powers of $\epsb$: it sees only
the last two history coordinates and the appended symbol. Lifting the
memory-two first-order solution, potentials and bound coefficient
included, by those suffix coordinates therefore solves the linearised
equations at any larger memory, and Lemma~\ref{lem:nonsing} identifies
the lift with the first variation there. Explicitly
$a_{00} = -\beta\ln 2/r$, $a_{10} = \beta^2\ln2\,(2/r-1)$. Next let $q_\theta(c\mid y) = Q_\theta(c\mid y)/\epsb$, $c \in \{0,1\}$,
be the prediction conditional on no current erasure, \eqref{eq:Qgeneral}
being the ternary kernel, and $q_0$ its value at $\theta_0$. With $Y$ the
output history,
$F_\mu(\theta,\eps) - F_\mu(\theta_0,\eps)
= \epsb\,\mathbb{E}\,D(q_0(\cdot\mid Y)\|q_\theta(\cdot\mid Y))$, the
expectation over the fixed Parry law and the erasure patterns at
probability $\eps$; the ternary divergence is $\epsb$ times the binary
one, the equal-erasure term vanishing. Being a divergence, it has vanishing
first $\theta$-derivative at $\theta_0$ for every $\eps$, which removes
any mixed parameter-erasure term; since $\theta(\eps)-\theta_0 = O(\eps)$,
only the zero-erasure Hessian survives at second order. With $\pi_{00} = 1/r$ and $\pi_{10} = \beta/r$ that
response is $[\pi_{00}a_{00}^2 + \pi_{10}a_{10}^2]/[2\ln2\,\beta^3]
= (12r/25-1)\ln2$. Adding $A$ gives \eqref{eq:U2}.
\end{IEEEproof}

Only the first source variation enters, so Theorem~\ref{thm:quad} says
nothing about higher derivatives of the branch and does not rest on
Conjecture~\ref{conj:loc}.

\subsection{Higher orders: computed values}
\label{sec:higher}

Beyond the quadratic we report computation, not theorems.
Table~\ref{tab:coeff} lists $b_j$ computed at memory $j+1$ for $j \le 9$
with its last change $D_j$. Over the computed range $1 \le \mu \le 11$
each $b_j$, $j \le 9$, agreed beyond $40$ digits at every $\mu \ge j+1$,
with $b_j^{(j)} \ne b_j^{(j+1)}$ for $1 \le j \le 9$: evidence over
finitely many memories, not an identity.

\begin{conjecture}[Stabilisation]
\label{conj:loc}
For every $j$, $b_j^{(\mu)} = b_j^{(j+1)}$ for all $\mu \ge j+1$.
\end{conjecture}

The supporting heuristic is a lookback count: at order $j$ only patterns
with $i \le j$ erasures contribute, each through source order
$k \le j-i$, and a predictive coefficient of source order $k$ with $i$
erasures plausibly needs at most $k+i+1 \le j+1$ recent coordinates,
the observed threshold. A proof would need that for the posterior jets, indexed by $i$ as well
as $k$, plus an explicit marginalisation of the older erasure variables,
whose counts and weights $\eps^i\epsb^{\,\mu-i}$ depend on $\mu$. A bound
in $k$ alone will not do: the histories $(0,E,\dots,E)$ and $(1,E,\dots,E)$ predict
differently by $P^\mu(1\mid1)-P^\mu(1\mid0) = \rho^{\,\mu}$,
$\rho = -\phi^{-2}$: for any fixed $M$, taking $\mu > M$ gives two
histories with identical $M$-coordinate suffixes but different
predictions. Such patterns carry $\mu-1$ erasures and enter only at
high order.

We tested the source side only. At $\mu = 9$ the grouping of
$\theta_s^{(k)}$ by the last $k+1$ coordinates agrees to $30$ digits for
$1 \le k \le 7$, failing at $k$, with $\theta^{(0)}$ constant;
separately the grouped functions agree across $\mu = 5$ and $7$ for
$k \le 4$, that pair's sufficient-memory regime. That no smaller memory
suffices, $b_j^{(j)} \ne b_j^{(j+1)}$ for $1 \le j \le 9$, is a separate
finite-range finding. The products $D_j\phi^{4(j+1)}$ lie within $4\%$ of $\tfrac12\log_2 e$
and approach it with alternating sign, consistent with a $\phi^{-4}$ per
order decay we neither prove nor bound.

\begin{table}[t]
\centering
\caption{Coefficients $b_j$ \emph{computed at memory} $j+1$. For
$j \le 2$ these are proved (Theorems~\ref{thm:main}, \ref{thm:quad}); for
$3 \le j \le 9$ they are computed, and observed to agree beyond $40$
digits at every $\mu$ with $j+1 \le \mu \le 11$, the range computed.
$D_j = |b_j^{(j+1)}-b_j^{(j)}|$, and $\tfrac12\log_2 e = 0.721348$.}
\label{tab:coeff}
\setlength{\tabcolsep}{3pt}
{\footnotesize
\begin{tabular}{clc@{\quad}clc}
\toprule
$j$ & \multicolumn{1}{c}{$b_j$} & $D_j\phi^{4(j+1)}$ &
$j$ & \multicolumn{1}{c}{$b_j$} & $D_j\phi^{4(j+1)}$ \\
\midrule
$0$ & $\phantom{-}0.694241913631$ & n/a &
$5$ & $-0.006909470247$ & $0.720605$ \\
$1$ & $-0.552786404500$ & $0.694919$ &
$6$ & $-0.003951052492$ & $0.721633$ \\
$2$ & $-0.078133737750$ & $0.736366$ &
$7$ & $-0.002436117378$ & $0.721239$ \\
$3$ & $-0.031756278613$ & $0.716441$ &
$8$ & $-0.001620365120$ & $0.721389$ \\
$4$ & $-0.013445068482$ & $0.723335$ &
$9$ & $-0.001162165898$ & $0.721332$ \\
\bottomrule
\end{tabular}}
\end{table}

\begin{remark}
Closed forms exist for the first three: $b_0 = \log_2\phi$,
$b_1 = 1/\sqrt5-1$, algebraic of degree two, and $b_2$ of
\eqref{eq:U2}. The $\log_2 3$ in $b_2$ enters through
$P^3(0\mid0) = 3\beta^3$, so a search omitting $\ln 3$ cannot find it.
For $b_4,b_5,b_6$ a $200$-digit search over the
$\mathbb{Q}(\sqrt5)$-span of degree-$\le2$ monomials in
$\{\ln\phi,\ln2,\ln3,\ln5\}$ over $\ln2$ returns no relation of height
below $10^5$: a statement about that basis, height and precision, not a
proof that none exists.
\end{remark}

\section{What the Bounds Certify About Capacity}
\label{sec:capacity}

Fix $\mu \ge 2$. For all sufficiently small $\eps > 0$ the locally
analytic branch of Lemma~\ref{lem:nonsing} is defined and gives
$C(\eps) \le B_\mu(\eps)$, and by Theorem~\ref{thm:main} the constant and
linear terms of the two agree exactly. Subtracting them and dividing by $\eps^2$, define the normalised
residual $R$ and record the one-sided statement
\begin{equation}
\begin{aligned}
R(\eps) &= \frac{C(\eps) - \log_2\phi - (1/\sqrt5-1)\eps}{\eps^2},\\[2pt]
\limsup_{\eps\downarrow0} R(\eps) &\;\le\; b_2^{(\mu)} .
\end{aligned}
\label{eq:onesided}
\end{equation}
No analogous statement about $C_3$ follows, since
$B_\mu(\eps)-\delta\eps^2+M\eps^3$ lies below $B_\mu$ for small $\eps>0$
and any $\delta>0$, $M$.

A lower estimate comes from achievability, following \cite{lihan2018}.
For the stationary input chain
\begin{equation}
P_\theta = \begin{bmatrix} 1-\theta & \theta\\ 1 & 0\end{bmatrix},
\quad
I_\theta(\eps) = \epsb^2\!\sum_{k\ge0}\eps^k H_\theta(X_0| X_{-k-1}),
\label{eq:markovrate}
\end{equation}
where $\theta$ is here the next-\emph{one} probability, in contrast with
the next-zero parameters $\theta_s$ of Section~\ref{sec:construction}.
Set $H_m = H_\theta(X_0\mid X_{-m})$, conditioning on the single symbol
$X_{-m}$ and not on the intervening block, and
$a_0 = H_1$, $a_1 = H_2-2H_1$, $a_2 = H_3-2H_2+H_1$. The maximiser at $\eps = 0$ is
$\theta_0 = \phi^{-2}$, and $a_0'(\theta_0)=0$. Rather than optimise, fix
the explicit admissible curve $\theta(\eps) = \theta_0
- [a_1'/a_0'']\eps$, which lies in $(0,1)$ for small $\eps$. With
$d = 2-\beta = \beta r$ one has, at $\theta_0$,
$a_0'' = -1/(\ln2\,\beta^3 d)$, $a_1' = (5\beta-2)/d^2$ and $a_2 = A$, so
this single input achieves
$\log_2\phi$, then $1/\sqrt5-1$, then
\begin{equation}
L_2 \;=\; a_2 - \frac{(a_1')^2}{2a_0''}
\;=\; A + \Big(\tfrac{103r}{100} - \tfrac94\Big)\ln 2 ,
\label{eq:L2}
\end{equation}
an exact evaluation of the first-order Markov expansion of
\cite{lihan2018}, not a new achievability result. Optimised first-order Markov
inputs therefore share the capacity's constant and linear coefficients,
differing only at second order; input Markov order and output
test-distribution memory should not be conflated.

Since $C(\eps) \ge I_{\theta(\eps)}(\eps)$, \eqref{eq:L2} bounds
$\liminf R$ below and Theorem~\ref{thm:quad} in \eqref{eq:onesided}
bounds $\limsup R$ above. Hence, with no second-order expansion of $C$
assumed,
\begin{equation}
L_2 \;\le\; \liminf_{\eps\downarrow0} R(\eps)
\;\le\; \limsup_{\eps\downarrow0} R(\eps) \;\le\; U_2 ,
\label{eq:bracket}
\end{equation}
with $U_2$ from \eqref{eq:U2} and width
$U_2 - L_2 = (25-11r)\ln2/20 \approx 0.01397565792053$. If the limit
exists it is $C_2$, and rounding outward
$-0.09210939567022 \le C_2 \le -0.07813373774967$. Both endpoints are
exact symbolic expressions, so no enclosure of a branch or of a global
optimiser is needed: the upper is Theorem~\ref{thm:quad}, the lower is
attained by the single admissible input above.

Theorem~\ref{thm:quad} also fixes what memory buys. For every fixed
$\mu \ge 3$ these cycle-balanced branches share the same $b_2^{(\mu)}$,
so increasing memory along them cannot improve the upper endpoint of
\eqref{eq:bracket}; memory two gives the weaker endpoint
$U_2 + (H(X_0)-H_3)$. Improving this endpoint requires going beyond the
cycle-balanced branches analysed here. Whether the analogous
stabilisation holds at higher orders is Conjecture~\ref{conj:loc}.

\section{Numerical Results}
\label{sec:numerics}

Removing the shared constant and linear terms, the residuals
$[\,\cdot-b_0-b_1\eps\,]/\eps^2$ of the explicit Markov input, $B_3$ and
$B_2$ were sampled at $25$ points of $\eps\in[0.01,0.25]$: each decreases
in $\eps$ and the ordering holds at every sample, with limits $L_2$,
$U_2$, $b_2^{(2)}$. These finite-$\eps$ values are not $C_2$;
\eqref{eq:bracket} concerns the limits. The memory-one residual diverges,
its linear coefficient differing.

At every solved point the free parameters and stationary probabilities
lie in $(0,1)$ and the arc residuals fall below $10^{-45}$ in $50$-digit
arithmetic, and below $10^{-85}$ in $90$-digit arithmetic at the sampled
points; the gauge-fixed Jacobian is well conditioned, its smallest to
largest singular-value ratio staying near $0.13$--$0.18$ at $\mu=2$ and
$0.073$--$0.11$ at $\mu=3$ over the sampled
$\eps\in[0.01,0.25]$, the checked extreme ratios being $0.1297206$ and
$0.1832024$ at $\mu=2$.
Lemma~\ref{lem:nonsing} establishes existence only locally.

The coefficients of Table~\ref{tab:coeff} are obtained order by order
rather than by differencing solutions at many $\eps$. At $\eps = 0$ the
metric is $w_{s,c} = -\log_2 P(c\mid s)$, which involves $\theta_s$
alone and not the stationary law, so the Jacobian $J$ of
Lemma~\ref{lem:nonsing} is sparse and explicit:
$\partial R/\partial\theta_s$ is $-\phi/\ln2$ on the $c=0$ arc and
$\phi^2/\ln2$ on the $c=1$ arc, and $\partial R/\partial U = -1$.
Factoring $J$ once, the order-$j$ equations of the square system read
$Jv^{(j)} = -g_j$, with $v^{(j)}$ the Taylor coefficient, the $j$th
derivative at $\eps=0$ over $j!$, and $g_j$ assembled from lower orders;
each order then costs one cycle-Jacobian back-substitution plus a
stationary-series solve and the predictive brackets. A pattern with $i$
erased coordinates is needed only to order $j-i$, and patterns agreeing
on the unerased coordinates share a bracket. All ten coefficients at $\mu = 10$ take $75$\,s at $80$ digits. Three checks accompany the code. The summed truncated branch satisfies
every arc identity \eqref{eq:pot} at the expected $O(\eps^{K+1})$ scale,
not merely in $U$. Summing the series at real $\eps$ and comparing with a
direct solve agrees to the first omitted term ($6.09\times10^{-26}$
against $5.96\times10^{-26}$ at $\mu=6$, $\eps=0.02$); as that compares
two scalars, each $b_j$ is also recomputed at memory $j+1$ at two
precisions.

\section{Conclusion}

We gave small-erasure expansions of cycle-balanced dual bounds for the
$(1,\infty)$-constrained BEC, with output-history test distributions
constructed explicitly at every memory and certified by a potential
function. Proved here: every memory $\mu \ge 2$ reproduces the constant
and linear capacity coefficients, and every finite memory $\mu \ge 3$ gives
the same quadratic coefficient $U_2$ of \eqref{eq:U2} in closed form, so
increasing memory along these cycle-balanced branches cannot improve the
second-order upper endpoint.
With an explicit admissible first-order Markov input, the normalised
residual $R$ of \eqref{eq:onesided} has limiting inferior at least $L_2$
and limiting superior at most $U_2$, an exact endpoint difference of
$(25-11\sqrt5)\ln2/20$, with no second-order capacity expansion assumed.
Observed but not proved: $b_3,\dots,b_9$ settle at memory $j+1$ over the
memories computed, with last corrections consistent with a $\phi^{-4}$
per order decay. Proving Conjecture~\ref{conj:loc} is the main gap; it
needs erasure-count-indexed locality for the posterior jets, not only
the source coefficients. Whether the
construction is optimal at a given memory, whether the bounds are nested
in $\mu$, and whether the local branches of Lemma~\ref{lem:nonsing}
extend to all $\eps \in [0,1)$ remain open.

\section*{Acknowledgment}

The material in this letter originates in the author's doctoral research
at the Indian Institute of Technology Madras, supervised by
Prof.~Andrew Thangaraj, whose work on dual bounds for constrained
channels \cite{thangaraj2017,isit2018} is the direct antecedent of the
cycle-balanced construction of Section~\ref{sec:cycles}.

\section*{Disclosure of Generative AI Use}

An AI assistant (Claude, Anthropic) was used for symbolic and numerical
verification, including the integer-relation search behind the closed
form of $U_2$ in \eqref{eq:U2}; for step-by-step checking of the proofs,
which found a sign error in Theorem~\ref{thm:quad} and an ill-posed
clause in an earlier form of Conjecture~\ref{conj:loc}; and for help
with the exposition. The theorem statements and proof strategy are the
author's, who checked every statement, proof and numerical value and
takes full responsibility for this paper.

\end{document}